\documentclass[conference,compsoc]{IEEEtran}
\IEEEoverridecommandlockouts
\usepackage[T1]{fontenc}
\usepackage{cite}
\usepackage{amsmath,amssymb,amsfonts}
\usepackage{graphicx}
\usepackage{tikz}
\usetikzlibrary{arrows.meta,shapes.geometric,calc,positioning}
\usepackage{booktabs}
\usepackage{xcolor}
\usepackage{braket}
\usepackage{xspace}
\usepackage[hidelinks]{hyperref}
\newcommand{\paragraphB}[1]{\vskip 1pt\noindent\textit{\textbf{#1}.}\xspace}

\begin{document}

\title{Reinforcement Learning for Congestion Control in\\ Quantum Repeater Chains}
\author{
\IEEEauthorblockN{
Shahrooz Pouryousef\IEEEauthorrefmark{1},
Seyed Navid Elyasi\IEEEauthorrefmark{1},
Eneet Kaur\IEEEauthorrefmark{2},
Mohammad Saidur Rahman\IEEEauthorrefmark{3},
Rui Lin\IEEEauthorrefmark{1},
Don Towsley\IEEEauthorrefmark{4}
}
\IEEEauthorblockA{
\IEEEauthorrefmark{1}Chalmers University of Technology, Gothenburg, Sweden\\
\IEEEauthorrefmark{2}Cisco Quantum Labs, Santa Monica, CA 90404, USA\\
\IEEEauthorrefmark{3}Old Dominion University, Norfolk, VA, USA\\
\IEEEauthorrefmark{4}University of Massachusetts Amherst, Amherst, MA, USA
}
}
\maketitle

\begin{abstract}
In quantum repeater chains using sequential entanglement swapping, multiple entanglement
requests compete for limited link-level entanglement
generation resources, making congestion control
necessary to regulate request injection rates. Congestion control must therefore trade the delivery rate of entangled pairs against their fidelity, a trade-off that throughput-oriented classical controllers do not observe. We propose Coherence-Aware Congestion Control (CACC), a reinforcement learning-based controller that adjusts entanglement request rates using end-to-end feedback,
and investigate how reward design and fidelity feedback
affect its ability to balance delivery rate and fidelity.
We investigate three variants: CACC-C uses a
throughput-oriented reward, CACC-K optimizes an
asymptotic BBM92 secret-key reward, and CACC-F
additionally incorporates fidelity estimates from
end-node measurements. Through simulations, we show
that CACC adapts to changing network conditions and
tolerates congestion-independent swapping failures
that substantially degrade loss-based TCP performance.
However, optimizing throughput alone can sacrifice
entanglement fidelity. A secret-key-oriented reward
improves mean key generation by 41--54\% under short
memory coherence times, while fidelity feedback
enables adaptation to memory quality, achieving
71--96\% of the best swept constant-rate without swapping failures.
The learned policies generalize across repeater-chain
lengths without retraining. Nevertheless, delay-based
controllers remain competitive or superior in some
settings, and independently controlled flows exhibit
substantial unfairness. 

\end{abstract}

\begin{IEEEkeywords}
Quantum networks, sequential entanglement swapping, congestion control, quantum memories, reinforcement learning.
\end{IEEEkeywords}

\section{Introduction}\label{sec:intro}

Quantum networks distribute entanglement between distant nodes for quantum key distribution (QKD), distributed quantum computing and other applications~\cite{wehner2018quantum}. Over long distances, quantum repeaters extend entanglement through entanglement swapping~\cite{briegel1998quantum}. With sequential swapping, a source issues an end-to-end request that advances one link at a time. At each repeater, the request waits for a link-level pair, and a Bell-state measurement (BSM) extends the entanglement by one hop~\cite{deandrade2025sequential,pouryousef2024asynchronous}. 
This hop-by-hop establishment of end-to-end entanglement
resembles packet switching in classical networks,
allowing us to leverage decades of research on
packet-switched networks to analyze quantum-network
performance and adapt Internet-style transport
protocols~\cite{bacciottini2025leveraging,
xiao2024connectionless}. Among these transport mechanisms, congestion control
is particularly important when multiple requests compete for limited entanglement-generation resources. It regulates the rate at which sources inject requests
to efficiently utilize available capacity while avoiding excessive queueing and the associated degradation of entanglement fidelity.

Congestion control is well understood in classical networks, but in a repeater chain congestion has a cost without a classical counterpart. A waiting request holds qubits in decohering memories, so every queued request lowers the fidelity of the pair it eventually delivers. For applications such as QKD, a pair below a fidelity threshold is worthless. This is where classical controllers struggle. Loss-based controllers such as Reno and CUBIC~\cite{jacobson1988congestion,rfc9438} treat every loss as congestion, although a failed BSM drops a request regardless of the load. They can also adapt slowly when capacity changes. More fundamentally, classical controllers maximize the delivery rate from delay and loss signals, none of which reveals how quickly the memories decohere.

Prior work has studied the pieces of this problem, but not the decision that the source faces. Analytical work derives waiting-time and fidelity distributions in repeater chains~\cite{brand2020efficient}, optimizes memory cutoffs~\cite{inesta2023optimal} and characterizes sequential swapping~\cite{deandrade2025sequential,pouryousef2024asynchronous}, always for a given request process. Link- and network-layer designs~\cite{dahlberg2019link,kozlowski2020designing} and connectionless distribution~\cite{xiao2024connectionless} define the architecture. Bacciottini~\emph{et al.}~\cite{bacciottini2025leveraging} add TCP-style window control and active queue management that keeps the buffering time, and thus the fidelity, near a target, but leave open how a source should set its rate for a given application. Haldar~\emph{et al.}~\cite{haldar2024fast} use reinforcement learning (RL) inside the chain to decide when to swap or discard, which complements admission control at the edge.

These studies leave open an important question:
can a source learn to regulate its request rate
to maximize the utility of delivered entanglement,
rather than its delivery rate alone? To investigate
this question, we propose Coherence-Aware Congestion
Control (CACC), a reinforcement learning (RL)-based
controller that maps recent end-to-end feedback
to request-rate adjustments. We investigate how
the learning objective and available feedback
affect congestion-control performance by considering
three variants with a common architecture.
CACC-C uses a throughput-oriented reward,
CACC-K optimizes an asymptotic BBM92 secret-key
reward~\cite{bennett1992quantum}, and CACC-F
additionally incorporates fidelity estimates
obtained from end-node measurements.

Our contributions are twofold. First, we formulate
congestion control in sequential-swapping repeater
chains as a reinforcement learning (RL) problem,
accounting for the effects of queueing and quantum-memory
decoherence on entanglement fidelity and secret-key
generation. We design Coherence-Aware Congestion Control
(CACC), which learns to adjust source request rates
using end-to-end feedback, and investigate the effects
of quantum-aware rewards and fidelity observations
(Sections~\ref{sec:model} and~\ref{sec:cacc}).
Second, we evaluate CACC under varying network
conditions, memory coherence times, repeater-chain
lengths, and competing flows, comparing its performance
against loss- and delay-based congestion controllers
and constant-rate references (Section~\ref{sec:eval}).

Our results show that learning-based rate control can
improve adaptation to changing network conditions and
tolerate congestion-independent losses, but optimizing
throughput alone can sacrifice entanglement fidelity.
In contrast, a secret-key-oriented reward improves
the usefulness of delivered entanglement, increasing
mean secret-key generation by 41--54\% under short
memory coherence times. Incorporating fidelity feedback
further enables the controller to adjust its request
rate according to memory quality. Nevertheless,
delay-based controllers remain competitive or superior
in several settings, and the learned controllers can
achieve high aggregate secret-key rates at the expense
of fairness among competing flows. These findings
highlight the importance of quantum-aware objectives
and feedback, while identifying fair resource allocation
as an important challenge for learning-based congestion
control. The source code and simulation artifacts are available at
\url{https://anonymous.4open.science/r/rl_based_qunet-congestion-control-39A0/}.
\section{System Model and Problem Statement}\label{sec:model}

\begin{figure}[t]
\centering
\scalebox{0.93}{\begin{tikzpicture}[
  qn/.style={circle, draw=black, line width=0.6pt, minimum size=6.2mm, inner sep=0pt, font=\footnotesize},
  en/.style={qn, fill=blue!12},
  src/.style={star, star points=5, star point ratio=2.2, draw=black, fill=yellow!60, line width=0.4pt, minimum size=2.5mm, inner sep=0pt},
  mem/.style={rectangle, draw=black!70, fill=red!12, line width=0.4pt, minimum width=1.2mm, minimum height=2.2mm, inner sep=0pt},
  lab/.style={font=\scriptsize, align=center},
  arr/.style={-{Stealth[length=1.5mm]}, line width=0.6pt}
]
  \def\dx{1.62}
  \foreach \i in {0,...,4} {
    \coordinate (p\i) at (\i*\dx,0);
  }

  \node[en] (v0) at (p0) {$v_0$};
  \node[qn] (v1) at (p1) {$v_1$};
  \node[qn] (v2) at (p2) {$v_2$};
  \node[qn] (v3) at (p3) {$v_3$};
  \node[en] (v4) at (p4) {$v_4$};

  \foreach \a/\b in {0/1,1/2,2/3,3/4} {
    \draw[line width=0.6pt] (v\a) -- (v\b)
      coordinate[midway] (m\a);
    \node[src] at (m\a) {};
  }

  \node[lab, below=1.5mm of m2] {$\mu$};

  \draw[<->, line width=0.4pt, black!70]
    ($(p0)+(0,-0.30)$) --
    node[lab, below] {$2d$}
    ($(p1)+(0,-0.30)$);

  \foreach \i in {1,2,3} {
    \foreach \k in {0,1,2} {
      \node[mem] at
        ($(p\i)+(-0.16+0.16*\k,-0.56)$) {};
    }
  }
  \node[lab, anchor=west] at
    ($(p3)+(0.30,-0.56)$) {$M$/port};

  \node[
    draw,
    rounded corners=1.5pt,
    fill=orange!15,
    font=\scriptsize,
    align=center,
    line width=0.5pt,
    anchor=east
  ] (cc) at ($(p0)+(-0.55,0)$)
    {sender\\[-1pt]+ rate\\[-1pt]control};

  \draw[arr] (cc) -- (v0);

  \draw[arr, blue!70!black]
    ($(p0)+(0.10,0.50)$) --
    node[lab, above, pos=0.48, text=blue!70!black]
      {entanglement requests}
    ($(p4)+(-0.10,0.50)$);

  \draw[blue!70!black, line width=0.4pt, densely dotted]
    ($(p0)+(0.10,0.50)$) -- (v0);

  \draw[arr, red!70!black, dashed]
    ($(p3)+(0,0.32)$) --
    ($(p3)+(0,1.00)$) --
    node[lab, above, pos=0.55, text=red!70!black]
      {drop notice (BSM failure / memory overflow)}
    ($(p0)+(0,1.00)$) --
    ($(p0)+(0,0.36)$);

  \draw[arr, green!45!black]
    ($(p4)+(0,-0.33)$) --
    ($(p4)+(0,-1.10)$) --
    node[lab, below, pos=0.50, text=green!45!black]
      {ACKs (+ test-pair outcomes)}
    ($(p0)+(0,-1.10)$) --
    ($(p0)+(0,-0.33)$);

\end{tikzpicture}}
\caption{System model. The source admits requests at the rate set by its congestion controller. A waiting request holds a qubit in one of the $M$ memories of a repeater port until the next link generates a pair. The destination acknowledges delivered pairs, and repeaters send drop notices. The bottleneck link generates pairs at rate $\mu$; a message crosses a link in $2d$.}
\label{fig:system}
\end{figure}
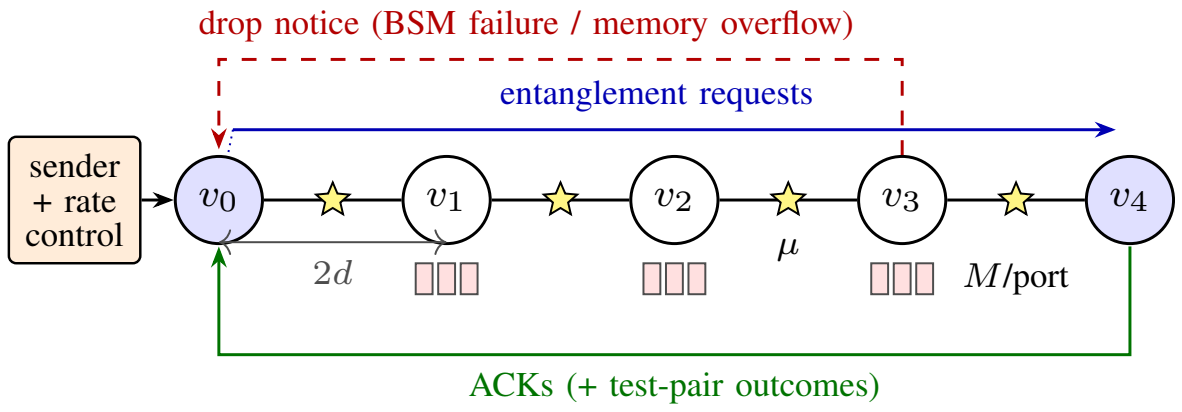

We describe how requests travel through a chain, quantify how waiting erodes fidelity, and state the problem that the source must solve.

\subsection{Network and Transport}\label{sec:transport}
A chain consists of nodes $v_0,\ldots,v_n$ joined by $n$ optical links, and the source $v_0$ requests entangled pairs shared with the destination $v_n$ (Fig.~\ref{fig:system}). Link $\ell$ has an entanglement-generation device at its midpoint, at classical delay $d_\ell$ from either end, so the propagation round-trip time is $\mathrm{RTT}=4\sum_\ell d_\ell$. The device attempts generation every $\tau$ seconds; each attempt succeeds independently with probability $p_\ell$, and every success is heralded to both ends. Since generation resumes one slot after a success, a saturated link produces pairs at rate
\begin{equation}\label{eq:capacity}
\mu_\ell=\frac{1}{(1/p_\ell+1)\,\tau}=\frac{p_\ell}{(1+p_\ell)\,\tau},
\end{equation}
and the bottleneck rate is $\mu=\min_\ell\mu_\ell$.

Each partially established pair travels as a quantum datagram, i.e., a memory qubit entangled with the source together with metadata that identifies the request and records the BSM outcomes needed for the final Pauli correction~\cite{bacciottini2025leveraging}. A request waits at each repeater until the next link generates a pair for it, and a BSM then extends the entanglement by one hop. The link controller reserves the request during heralding, so no surplus pair is generated for it~\cite{deandrade2025sequential}. Each node has $M$ memories per port, and when a port is full, its oldest qubit is discarded and the corresponding request is dropped. Service is best effort: a BSM failure or a memory overflow terminates a request after it has consumed resources.

The destination acknowledges every delivered pair, and a repeater that terminates a request sends a drop notice to the source. Queues are first-in first-out, so requests complete in order and an acknowledgment also reveals older outstanding requests as lost. A retransmission timeout (RTO) covers missing feedback. Its minimum is $\max(200\,\mathrm{ms},2\,\mathrm{RTT}_{\min})$, following the 200\,ms floor of Linux rather than the 1\,s recommended in~\cite{rfc6298}. The controller does not learn why a request was lost, and no node runs active queue management, so all differences between controllers originate at the source.

\subsection{Fidelity and Key Utility}\label{sec:fidelity}
Every request that waits in this chain holds qubits in memory, and this is where congestion costs quality. Pairs are Werner states $\rho_w=w\ket{\Phi^+}\!\bra{\Phi^+}+(1-w)\,\mathbb{I}_4/4$ with fidelity $F=(1+3w)/4$~\cite{werner1989quantum}. Storing one qubit for a duration $\Delta$ under depolarizing noise multiplies $w$ by $e^{-\Delta/T^*}$, where $T^*$ is the memory coherence time. A BSM multiplies the Werner parameters of its two input pairs, and its noise contributes a further factor $\alpha_j$ at repeater $v_j$. The delivered pair is therefore a Werner state~\cite{briegel1998quantum,deandrade2025sequential} with
\begin{equation}\label{eq:weff}
w_{\mathrm{e2e}}=\underbrace{\prod_{\ell=0}^{n-1}w_\ell\prod_{j=1}^{n-1}\alpha_j}_{w_{\mathrm{hw}}}\,
\exp\Big(-\underbrace{\sum_{q\in\mathcal{Q}}\frac{t_q}{T^*_{v(q)}}}_{B}\Big),
\end{equation}
where $w_\ell$ is the Werner parameter of fresh pairs on link $\ell$, $\mathcal{Q}$ is the set of qubits used to build the pair, and $t_q$ is the storage time of qubit $q$ at node $v(q)$, counted from its herald. Repeater qubits are stored until their BSM, and both end qubits until the source receives the acknowledgment, the earliest time at which both ends know that the pair exists. We model neither distillation nor memory cutoffs.

Equation~\eqref{eq:weff} separates the hardware noise $w_{\mathrm{hw}}$ from the storage exposure $B$. For $w_{\mathrm{hw}}>0$, a pair exceeds a target fidelity $F_{\mathrm{req}}>1/4$ if and only if
\begin{equation}\label{eq:budget}
B<\ln\frac{3\,w_{\mathrm{hw}}}{4F_{\mathrm{req}}-1}.
\end{equation}
We call the right-hand side the \emph{coherence budget}. Intuitively, every pair has a fixed allowance of storage: signaling spends part of it, and queueing spends the rest. For uniform memories, $B$ scales with $1/T^*$. The fidelity cost of a queue thus grows as the memories worsen, while its throughput benefit does not, so no fixed queue or delay target is optimal for all memories.

To weigh rate against fidelity, we value pairs by the asymptotic BBM92 secret-key rate~\cite{bennett1992quantum,shor2000simple}
\begin{equation}\label{eq:key}
R_{\mathrm{key}}=R\,g(F),\qquad g(F)=\big[1-2h_2(Q)\big]^+,
\end{equation}
where $R$ is the delivered-pair rate, $Q=\frac{2}{3}(1-F)$ is the quantum bit error rate (QBER) of a Werner pair, $h_2$ is the binary entropy and $[x]^+=\max(0,x)$. The unit prefactor assumes efficient biased-basis sifting~\cite{lo2005efficient}. The key fraction $g$ vanishes at $Q\approx0.110$, i.e., at the \emph{BBM92 threshold} $F\approx0.835$, and falls steeply as $F$ approaches it from above. A higher pair rate can therefore reduce $R_{\mathrm{key}}$ if it lowers the fidelity. For a set of pairs, $F$ is their mean fidelity, which determines the pooled QBER. For all controllers, we neglect finite-key effects and the pairs consumed by parameter estimation.

\paragraphB{Problem statement}\label{sec:problem}
Putting these pieces together, the source sets its request rate once per control interval without knowing $\mu$ or $T^*$, which may change over time, and without observing queues or memory occupancy. It receives acknowledgments and drop notices and, if the end nodes test some delivered pairs, a fidelity estimate. Its goal is to maximize the key rate $R_{\mathrm{key}}$ of the pairs delivered during a session. In our model, decoherence changes only the Werner parameters of stored pairs and affects neither the timing of events nor the loss of requests. Under any fixed policy that relies on this feedback alone, two chains that differ only in $T^*$ therefore produce statistically identical acknowledgments and drop notices, yet their key-maximizing rates generally differ (Section~\ref{sec:q2}). A controller that is to adapt its load to the memory quality must therefore observe that quality. These two insights, the coherence budget and the invisibility of $T^*$, shape the design of CACC.

\section{Coherence-Aware Congestion Control}\label{sec:cacc}

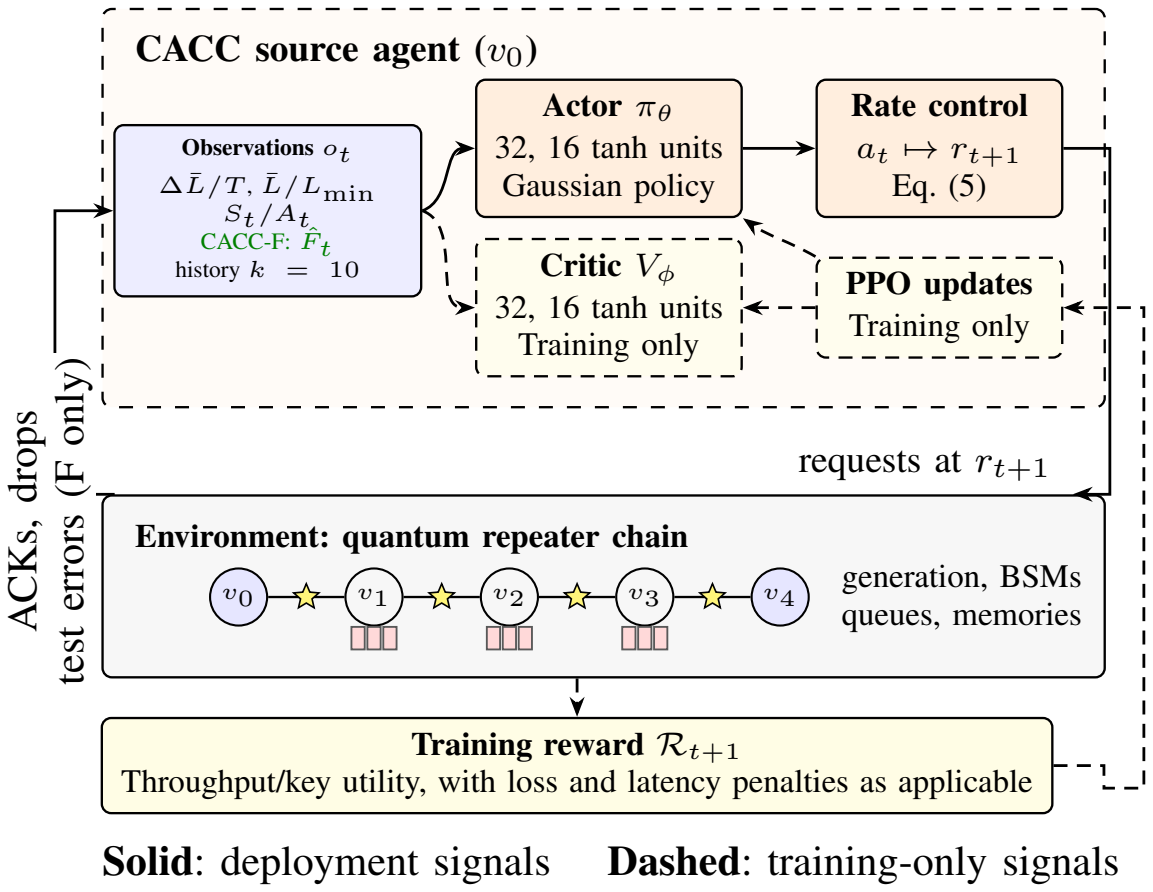
\begin{figure}[t]
\centering
\resizebox{0.88\columnwidth}{!}{%
\begin{tikzpicture}[
    font=\scriptsize, >={Stealth[length=1.5mm]},
    frame/.style={draw, rounded corners=2pt, line width=0.5pt},
    block/.style={draw, rounded corners=2pt, line width=0.5pt, align=center, inner sep=3pt},
    signal/.style={->, line width=0.6pt},
    training/.style={->, densely dashed, line width=0.6pt},
    qnode/.style={circle, draw, line width=0.45pt, minimum size=4.3mm, inner sep=0pt, font=\tiny},
    source/.style={star, star points=5, star point ratio=2.2, draw, fill=yellow!65, line width=0.35pt, minimum size=2mm, inner sep=0pt},
    memory/.style={rectangle, draw=black!65, fill=red!15, minimum width=1mm, minimum height=1.7mm, inner sep=0pt}
]
    \node[frame, dashed, fill=orange!3, minimum width=7.55cm,
          minimum height=3.0cm] (agent) at (3.85,1.8) {};
    \node[anchor=north west, font=\footnotesize\bfseries]
          at ($(agent.north west)+(0.13,-0.08)$) {CACC source agent ($v_0$)};

    \node[block, fill=blue!7, text width=2.10cm, font=\tiny]
          (obs) at (1.32,1.78) {\textbf{Observations $o_t$}\\[2pt]
          $\Delta\bar L/T$, $\bar L/L_{\min}$\\
          $S_t/A_t$\\
          \textcolor{green!50!black}{CACC-F: $\hat F_t$}\\
          history $k=10$};

    \node[block, fill=orange!13, minimum width=2.0cm]
          (actor) at (3.89,2.25) {\textbf{Actor $\pi_\theta$}\\[1pt]
          32, 16 tanh units\\Gaussian policy};
    \node[block, densely dashed, fill=yellow!8, minimum width=2.0cm]
          (critic) at (3.89,1.05) {\textbf{Critic $V_\phi$}\\[1pt]
          32, 16 tanh units\\Training only};
    \node[block, fill=orange!13, minimum width=1.85cm]
          (rate) at (6.38,2.25) {\textbf{Rate control}\\[1pt]
          $a_t\mapsto r_{t+1}$\\Eq.~\eqref{eq:action}};
    \node[block, densely dashed, fill=yellow!8, minimum width=1.85cm]
          (ppo) at (6.38,1.05) {\textbf{PPO updates}\\[1pt]Training only};

    \draw[signal] (obs.east) to[out=20,in=180] (actor.west);
    \draw[training] (obs.east) to[out=-20,in=180] (critic.west);
    \draw[signal] (actor.east) -- (rate.west);
    \draw[training] (ppo.west) -- (critic.east);
    \draw[training] (ppo.north west) to[out=150,in=-35] (actor.south east);

    \node[frame, fill=black!3, minimum width=7.55cm,
          minimum height=1.37cm] (env) at (3.85,-1.05) {};
    \node[anchor=north west, font=\scriptsize\bfseries]
          at ($(env.north west)+(0.13,-0.10)$) {Environment: quantum repeater chain};
    \foreach \i in {0,...,4} {\coordinate (p\i) at ({1.1+1.02*\i},-1.13);}
    \node[qnode,fill=blue!10] (v0) at (p0) {$v_0$};
    \node[qnode] (v1) at (p1) {$v_1$};
    \node[qnode] (v2) at (p2) {$v_2$};
    \node[qnode] (v3) at (p3) {$v_3$};
    \node[qnode,fill=blue!10] (v4) at (p4) {$v_4$};
    \foreach \a/\b in {0/1,1/2,2/3,3/4} {
        \draw[line width=0.5pt] (v\a) -- (v\b) coordinate[midway] (m\a);
        \node[source] at (m\a) {};
    }
    \foreach \i in {1,2,3} {
        \foreach \k in {0,1,2} {
            \node[memory] at ($(p\i)+({-0.12+0.12*\k},-0.31)$) {};
        }
    }
    \node[anchor=west, align=left, font=\scriptsize]
          at (5.52,-1.14) {generation, BSMs\\queues, memories};

    \draw[signal] (rate.east) -- ++(0.35,0)
          |- ($(env.north east)+(-0.25,0)$);
    \node[font=\footnotesize, anchor=east] at (7.35,-0.14) {requests at $r_{t+1}$};

    \coordinate (fbStart) at ($(env.north west)+(0.10,0)$);
    \coordinate (fbLeft) at ($(fbStart)+(-0.45,0)$);
    \coordinate (fbTop) at (fbLeft |- obs.west);
    \draw[signal] (fbStart) -- (fbLeft)
          -- node[midway, left=1pt, rotate=90, font=\small,
                  align=center, fill=white, inner sep=0.7pt]
             {ACKs, drops\\test errors (F only)}
             (fbTop) -- (obs.west);

    \node[block, fill=yellow!12, text width=6.95cm, font=\scriptsize]
          (reward) at (3.65,-2.40)
          {\textbf{Training reward $\mathcal R_{t+1}$}\\
          Throughput/key utility, with loss and latency penalties as applicable};
    
        \draw[training]
            (env.south -| reward.north) -- (reward.north);
        
    \draw[training] (reward.east) -- ++(0.38,0)
          -- ++(0,-0.17) -- (7.92,-2.57)
          |- (ppo.east);

    \node[font=\small, anchor=west] at (-0.05,-3.15)
          {\textbf{Solid}: deployment signals \quad \textbf{Dashed}: training-only signals};
\end{tikzpicture}%
}
\caption{CACC control loop. Solid arrows denote signals used during deployment, and dashed arrows denote signals used only in offline training with proximal policy optimization (PPO). Only CACC-F observes the fidelity estimate $\hat F_t$.}
\label{fig:rlloop}
\end{figure}

CACC turns these insights into a controller. It runs at the source and updates the request rate once per monitoring interval (MI) from end-to-end feedback (Fig.~\ref{fig:rlloop}). Since the source sees the chain only through this feedback, we formulate rate control as a partially observable RL problem in which the source is the agent and the chain is the environment. At the end of MI $t$, the agent receives an observation $o_t$ and selects an action $a_t$ that sets the rate for MI $t+1$. The resulting deliveries and losses determine the reward $\mathcal{R}_{t+1}$. A policy $\pi_\theta(a_t\mid o_t)$ is trained to maximize the expected discounted return $\mathbb{E}_{\pi_\theta}\big[\sum_{t\ge0}\gamma^t\mathcal{R}_{t+1}\big]$.

\subsection{Actions and Observations}
\paragraphB{Actions}
As in Aurora~\cite{jay2019deep}, the source paces requests at a constant rate $r_t$ during MI $t$ and updates the rate multiplicatively:
\begin{equation}\label{eq:action}
r_{t+1}=\begin{cases} r_t\,(1+\eta a_t), & a_t\ge0,\\ r_t/(1-\eta a_t), & a_t<0,\end{cases}
\end{equation}
where $\eta=0.05$ and $a_t$ is clipped to $[-10,10]$. One action thus changes the rate by at most a factor of 1.5, and actions $a$ and $-a$ cancel. The rate is additionally limited to $[20,10^5]$ requests/s; these limits lie far outside the operating range of our experiments.

\paragraphB{Observations}
From the acknowledgments and drop notices of each MI, the source computes the latency gradient, the latency ratio and the sending ratio used by Aurora~\cite{jay2019deep}:
\begin{equation}\label{eq:stats}
x_t=\Big(\frac{\bar L_t-\bar L_{t-1}}{T},\;\frac{\bar L_t}{L_{\min}},\;\frac{S_t}{A_t}\Big).
\end{equation}
Here, $T$ is the duration of the MI, $\bar L_t$ is the mean RTT of the requests acknowledged in MI $t$, $L_{\min}$ is the smallest value of $\bar L_t$ observed so far, and $S_t$ and $A_t$ are the numbers of requests sent and acknowledged in MI $t$. The sending ratio is capped at 10. If no request is acknowledged in an MI, $\bar L_t$ keeps its previous value and the sending ratio is set to 10, or to 1 if no request was sent. The policy observes the $k=10$ most recent vectors, $o_t=(x_{t-9},\ldots,x_t)$, which capture trends in the feedback without revealing queues, generation rates or memory occupancy.

\paragraphB{Monitoring intervals}
Following PCC~\cite{dong2015pcc}, an MI should contain about 50 requests; at low rates its duration is capped at $T_{\max}$, but it never lasts less than the minimum RTT. At the start of each MI, the source therefore sets $T=\max\big(\mathrm{RTT}_{\min},\min(50/r_t,T_{\max})\big)$, where $\mathrm{RTT}_{\min}$ is the minimum RTT measured so far and $T_{\max}$ is 60\,ms on the base chain and 100\,ms on the 125\,km chain of Section~\ref{sec:setup}. Training and deployment use the same rule.

\subsection{Reward Design}\label{sec:rewards}
The reward is where the quantum cost of congestion enters the controller.

\paragraphB{Throughput reward}
CACC-C rewards throughput and penalizes latency inflation and request loss:
\begin{equation}\label{eq:rthr}
\mathcal{R}^{\mathrm{thr}}_t=u_t-\beta_L\max\Big(0,\frac{\bar L_t}{L^0}-1\Big)-\beta_\varepsilon\,\varepsilon_t,
\end{equation}
where $u_t$ is the delivered-pair rate normalized by $\mu$, $L^0$ is the RTT of the empty chain, and $\varepsilon_t$ is the loss fraction of MI $t$. It counts the losses detected in MI $t$ through drop notices, acknowledgment gaps or timeouts, each lost request once, and divides them by the number of requests sent in that MI. We set $\beta_L=0.1$ and $\beta_\varepsilon=1$. Since CACC-C follows Aurora's design, it also serves as a learned controller that ignores entanglement quality.

\paragraphB{Secret-key reward}
CACC-K instead rewards what the application values: it weights the delivered pairs by their key fraction~\eqref{eq:key} and drops the latency penalty, since fidelity already prices delay:
\begin{equation}\label{eq:rskr}
\mathcal{R}^{\mathrm{skr}}_t=u_t\,\frac{g(\bar F_t)}{g(F_n)}-\beta_\varepsilon\,\varepsilon_t,
\end{equation}
where $\bar F_t$ is the mean fidelity of the pairs delivered in MI $t$. The normalizer $F_n=(1+3w_{\mathrm{hw}}e^{-t_u/T^*})/4$ is the fidelity of a pair that crosses the unloaded chain, where $T^*$ is the coherence time of the training episode and $t_u$ is the approximate total storage time of the pair (0.15\,s on the base chain and 0.012\,s on the 125\,km chain). The normalization makes rewards comparable across coherence times, and $g(F_n)\gtrsim0.04$ throughout our training ranges. Because $g$ is nonlinear, the per-MI reward is only a proxy; all reported key rates use the QBER pooled over the entire measurement window.

\subsection{Fidelity Feedback}\label{sec:fidfeedback}
As argued in Section~\ref{sec:problem}, transport feedback cannot reveal the coherence time, so CACC-F also observes a fidelity estimate. As in QKD parameter estimation~\cite{shor2000simple}, the end nodes measure a fraction $\xi=0.1$ of the delivered pairs, and the fidelity of a Werner pair follows from its QBER as $F=1-\frac{3}{2}Q$. We model the numbers of tested pairs and observed errors in MI $t$ as $m_t\sim\mathrm{Bin}(A_t,\xi)$ and $e_t\sim\mathrm{Bin}\big(m_t,\frac{2}{3}(1-\bar F_t)\big)$, and pool them over time with forgetting factor $\delta=0.98$:
\begin{equation}\label{eq:fhat}
\hat F_t=1-\frac{3}{2}\,\frac{E_t}{N_t},\qquad
\begin{aligned}E_t&=\delta E_{t-1}+e_t,\\ N_t&=\delta N_{t-1}+m_t,\end{aligned}
\end{equation}
where $E_0=N_0=0$. The estimate is updated only in MIs with $m_t>0$ and equals 1 before the first test. Test outcomes travel with the acknowledgments of the tested pairs, so $\hat F_t$ is available at the end of MI $t$. CACC-F appends $\hat F_t$ to each observation vector $x_t$ and uses the reward~\eqref{eq:rskr}. Testing is modeled statistically and does not remove pairs, and, as for all controllers, its overhead is not deducted from the reported key rates.

\subsection{Training and Deployment}
The actor and the critic are separate fully connected networks with hidden layers of 32 and 16 tanh units~\cite{jay2019deep}, fed with the flattened observation history (30 features, or 40 for CACC-F). The actor outputs the mean of a Gaussian with a learned, state-independent standard deviation. We train with proximal policy optimization (PPO)~\cite{schulman2017proximal} in Stable-Baselines3 (clipping parameter 0.2, ten epochs per update, value-loss coefficient 0.5, no entropy bonus, running observation normalization) and generalized advantage estimation with $\gamma=0.99$ and $\lambda_{\mathrm{GAE}}=0.95$. Five parallel environments with 256-step rollouts give 1280 transitions per update; a step is one MI and an episode lasts 20\,s. We train three independent seeds per configuration for $6\times10^5$ steps ($3\times10^5$ for multi-flow policies). Each episode generates a new chain: the bottleneck rate is redrawn every 1--4\,s, and the RTT or memory size, $T^*$, BSM failure probability, request-queue limit and initial rate are drawn from the training ranges in Section~\ref{sec:eval}. Rewards are computed in training from the exact delivered fidelity and the bottleneck rate supplied by the simulator; neither is ever an observation. At deployment, only the actor runs, taking its mean action. CACC-C and CACC-K then need only transport feedback, and CACC-F additionally needs $\hat F_t$, which the end nodes compute from their tests.

\section{Evaluation}\label{sec:eval}

Our evaluation examines the performance of CACC in quantum repeater
chains, focusing on the following questions: (i) Can CACC handle changing and imperfect network conditions (Section~\ref{sec:q1})? (ii) What do quantum-aware rewards and fidelity observations add (Section~\ref{sec:q2})? (iii) Does the learned behavior transfer to other chain lengths and to competing flows (Section~\ref{sec:q3})? 
We evaluate these aspects by comparing CACC with established
congestion-control mechanisms in terms of entanglement delivery
rate, fidelity, secret-key rate and fairness.

\subsection{Experimental Setup}\label{sec:setup}
\paragraphB{Simulator and chains}
We extend the SimPy-based discrete-event simulator of~\cite{bacciottini2025leveraging} with the transport layer of Section~\ref{sec:transport}, request reservation, per-qubit storage accounting according to~\eqref{eq:weff}, BSM failures, finite memories and time-varying generation rates. The \emph{base chain} has five nodes and four links. Its bottleneck generates $\mu=2500$ pairs/s and the other links $4\mu$ (Table~\ref{tab:params}). Each link's success probability is set through~\eqref{eq:capacity} to give its rate, so $\tau$ only sets the time granularity. Rate and RTT are set independently, so this chain isolates individual effects.

The \emph{125\,km chain} is physically grounded. Its links are 25, 25, 50 and 25\,km long. An attempt on a link of length $D$ succeeds with probability $0.4\,e^{-D/D_{\mathrm{att}}}$, where $D_{\mathrm{att}}=22$\,km corresponds to 0.2\,dB/km of fiber loss and 0.4 is the device efficiency. With $\tau=100\,\mu$s, \eqref{eq:capacity} gives 396 pairs/s on the 50\,km bottleneck, and with 5\,$\mu$s/km of propagation delay, the RTT is 1.25\,ms. Each port has 20 memories, and random generation times rather than propagation dominate the latency.

\begin{table}[t]
\centering
\caption{Parameters of the base chain (swept ranges in parentheses).}\label{tab:params}
\footnotesize
\begin{tabular}{@{}lr@{}}
\toprule
Parameter & Value \\
\midrule
Bottleneck generation rate $\mu$ & 2500 pairs/s (250--32000)\\
Generation rate of the other links & $4\mu$\\
Round-trip time & 60\,ms (2--256)\\
Memories per port $M$ & 1000 (5--1280)\\
Link-level Werner parameter $w_\ell$ & 0.995\\
BSM noise factor $\alpha_j$ & 0.996\\
End-to-end BSM failure probability & 0 (0--8\%)\\
Memory coherence time $T^*$ & 1\,s (0.5--10)\\
Attempt period $\tau$ & 1\,$\mu$s\\
Minimum RTO & $\max(200\,\mathrm{ms},2\,\mathrm{RTT}_{\min})$\\
\bottomrule
\end{tabular}
\end{table}

\paragraphB{Training}
Unless stated otherwise, each variant is trained with three seeds on randomized five-node chains that carry one backlogged request flow (Section~\ref{sec:cacc}), and it is evaluated without retraining or fine-tuning.

\paragraphB{Baselines and reference}
Reno~\cite{jacobson1988congestion} and CUBIC~\cite{rfc9438} bound the number of outstanding requests by a congestion window that grows while acknowledgments arrive. After a loss, Reno halves the window and CUBIC multiplies it by 0.7, and both reset it to one after an RTO. Both thus treat every loss, including a BSM failure, as congestion; we call them loss-based TCP. Vegas~\cite{brakmo1995vegas} instead keeps between two and four requests queued, estimated from the gap between expected and observed delivery rates, and it also reduces its window on loss. Vegas-NL keeps the delay rule of Vegas but ignores all loss signals other than RTOs.

As a reference, we sweep constant request rates from 50\% to 100\% of $\mu$ and report the one with the highest key rate, the \emph{best constant rate}. It is a strong reference but not an upper bound.  Utilization is the delivered-pair rate divided by $\mu$. Values $x\pm y$ and error bars give the mean and standard deviation across seeds for learned controllers and across repeated runs for the others.

\paragraphB{Coherence budget of the base chain}
We first compute the budget~\eqref{eq:budget} of the base chain, which explains most of what follows. With the parameters of Table~\ref{tab:params}, $w_{\mathrm{hw}}=0.995^4\cdot0.996^3\approx0.968$. A pair thus exceeds the BBM92 threshold only if $B<0.216$, and the best possible fidelity is $(1+3w_{\mathrm{hw}})/4\approx0.976$. A pair that crosses the unloaded chain accumulates about $t_u=0.15$\,s of storage, summed over its qubits (Section~\ref{sec:rewards}). At $T^*=1$\,s, this gives $B\approx0.15$ and $F\approx0.875$, consistent with the 0.878 that CUBIC attains with nearly empty queues (Fig.~\ref{fig:dynamic}).

Queueing must therefore fit into the remaining margin of $0.216-0.15\approx0.066$. A waiting request exposes two qubits: the qubit it holds at the repeater and the end qubit at the source. The margin thus corresponds to only about 33\,ms of total queueing delay. For $T^*<0.15/0.216\approx0.69$\,s, signaling alone exceeds the budget, and no controller can generate a key.

\subsection{Robustness to Classical Impairments}\label{sec:q1}

\begin{figure}[t]
\centering
\includegraphics[width=0.8\columnwidth]{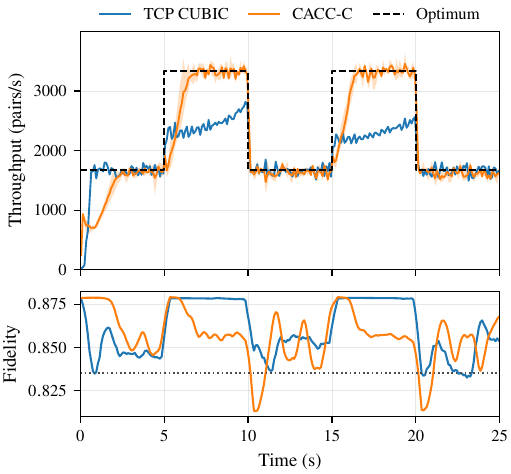}
\caption{Bottleneck capacity alternating every 5\,s between 1667 and 3333 pairs/s: delivered throughput (top) and fidelity (bottom) of CACC-C and CUBIC. The dashed line, labeled Optimum, is the instantaneous bottleneck capacity.}
\label{fig:dynamic}
\end{figure}

We first examine how CACC-C responds to changes in
the bottleneck link's entanglement generation rate. In Fig.~\ref{fig:dynamic}, the other links generate 13332 pairs/s, the RTT is 60\,ms, each port has 1000 memories, at most 100 requests may wait at a repeater, and no BSM fails. After each increase, CACC-C reaches 90\% of the new capacity within $1.3\pm0.2$\,s and uses 92\% of it on average (3064 pairs/s). CUBIC does not reach 90\% before the capacity drops again and averages 71\% (2362 pairs/s). The difference lies in the control laws. One CACC action, taken once per MI (60\,ms here), can raise the rate by 50\%, whereas CUBIC's window growth depends on the time since its last reduction.

Fast adaptation has a price, however. After a decrease, CACC-C needs 0.9\,s to bring its rate within 110\% of the new capacity, compared with 0.3\,s for CUBIC. In the high-capacity phases, it also keeps more requests waiting (94 versus 39). These requests consume coherence budget, so its mean fidelity in these phases is lower (0.862 versus 0.878). Both means stay above the BBM92 threshold, although CACC-C dips briefly below it after each decrease.

\paragraphB{BSM failures}
BSM failures pose a different challenge, because they terminate requests independently of the load. With a 2500 pairs/s bottleneck, a 60\,ms RTT, at most 10 waiting requests per repeater and an end-to-end failure probability $p_{\mathrm{f}}=1\%$, CUBIC delivers only 167 pairs/s. Because it treats every failure as congestion, its window stays near the loss-limited average of additive-increase/multiplicative-decrease control, $1.22/\sqrt{p_{\mathrm{f}}}\approx12$ requests~\cite{mathis1997macroscopic}, which CUBIC emulates at small windows~\cite{rfc9438}. This is far below the $\mu\,\mathrm{RTT}=150$ requests needed to keep the bottleneck busy. CACC-C, whose rate does not react to each individual loss, delivers 1857 pairs/s, eleven times more, at the same fidelity of 0.879. Without the queue limit, the utilization of Reno and CUBIC collapses to about 8\% at 1\% failures, whereas CACC-C retains more than 80\% up to 8\% failures, beyond the 5\% seen in training.

\begin{figure}[t]
\centering
\includegraphics[width=0.9\columnwidth]{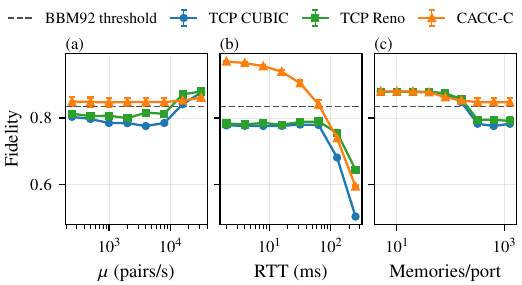}
\caption{Delivered fidelity around the base values in Table~\ref{tab:params} as a function of (a) the bottleneck generation rate, (b) the RTT and (c) the number of memories per port. The dashed line marks the BBM92 threshold.}
\label{fig:robustness}
\end{figure}

\paragraphB{Parameter sweeps}
We next ask whether these gains hold across operating conditions. Fig.~\ref{fig:robustness} varies one parameter at a time around the base values in Table~\ref{tab:params}, without a limit on waiting requests. Without BSM failures, loss-based windows grow until the memories overflow, so Reno and CUBIC sustain standing queues. For bottleneck rates up to 8000 pairs/s, their fidelity is 0.78--0.82, below the threshold. By~\eqref{eq:weff}, a fidelity of 0.78 corresponds to $B\approx0.32$, about 0.17 more than an unloaded pair, or roughly 80\,ms of extra waiting. CACC-C keeps its fidelity between 0.847 and 0.861 over the entire rate sweep, including rates outside its training range, while using 95--97\% of the bottleneck. Only at the two highest rates do the TCP variants match or slightly exceed CACC-C, because a queue bounded by the same memories then drains in a time inversely proportional to $\mu$.

The RTT sweep follows the coherence budget directly. At 2\,ms, storage is negligible: CACC-C reaches about 0.97, close to the hardware limit of 0.976, while TCP remains near 0.78. Signaling exposure grows roughly linearly with the RTT, so extrapolating $B\approx0.15$ at 60\,ms suggests that even an unloaded pair exhausts the budget at about 87\,ms. Consistently, every controller falls below the threshold from 128\,ms onward, and at 256\,ms CACC-C falls slightly below Reno.

The memory sweep shows that more memory does not help TCP. With few memories, the memory limit caps every queue, and all controllers deliver about 0.88. Beyond about 160 memories per port, the TCP windows grow into longer queues and their fidelity drops to about 0.78. CACC-C, whose reward penalizes latency inflation, holds about 0.85.

In short, learned rate control tolerates congestion-independent losses and avoids standing queues, also outside its training range. With a throughput reward, however, its faster adaptation costs fidelity, which motivates the quantum-aware variants.

\begin{figure*}[t]
\centering
\includegraphics[width=0.79\textwidth]{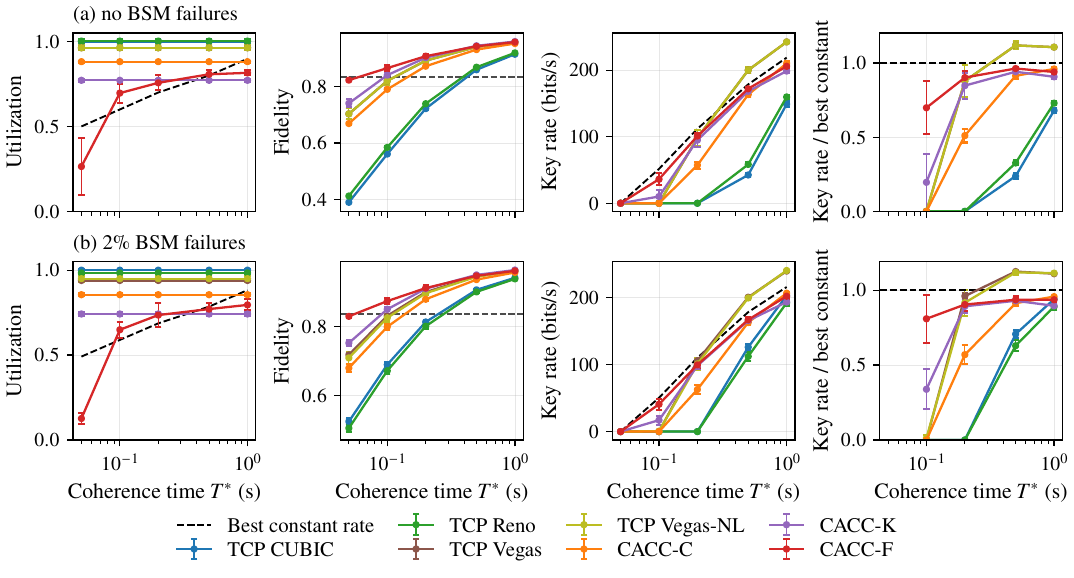}
\caption{The 125\,km fiber chain as a function of the memory coherence time $T^*$, (a) without and (b) with 2\% end-to-end BSM failures. From left to right: utilization, delivered fidelity (dashed: BBM92 threshold), secret-key rate, and key rate relative to the best constant rate. Learned controllers show the mean and standard deviation over three seeds.}
\label{fig:real}
\end{figure*}

\begin{figure}[t]
\centering
\includegraphics[width=0.78\columnwidth]{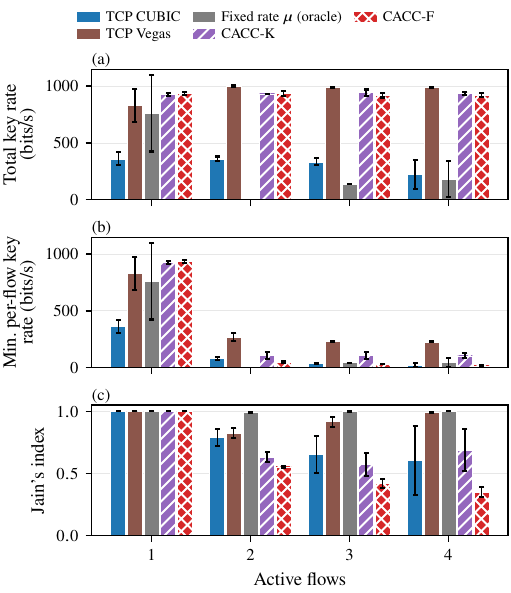}
\caption{Competing flows on the base chain at $T^*=2$\,s: (a) aggregate key rate, (b) minimum per-flow key rate and (c) Jain's fairness index. The learned policies were trained with a single flow. In the bars labeled Fixed rate $\mu$ (oracle, since it requires knowing $\mu$), every source sends at the bottleneck rate without congestion control.}
\label{fig:fairness}
\end{figure}

\subsection{The Value of Quantum Awareness}\label{sec:q2}
\paragraphB{Base chain}
We train CACC-C, CACC-K and CACC-F with identical training distributions over $T^*$ and BSM failures and evaluate them for $T^*$ between 0.5 and 10\,s. At $T^*=1$\,s, the standing queues of Reno and CUBIC exceed the 33\,ms margin, so they generate no key although the bottleneck is fully used. The learned controllers keep shorter queues, and the reward determines how well they use the small margin.

At this coherence time, CACC-K generates $314\pm36$ and $319\pm39$ bits/s without and with 2\% BSM failures, respectively, compared with $204\pm137$ and $226\pm125$ bits/s for CACC-C. The secret-key reward thus raises the mean key rate by 41--54\% and reduces the spread across seeds by a factor of three to four. CACC-K achieves this by running the bottleneck at a slightly lower load, which raises the fidelity where $g$ is steep. CACC-C has no incentive to trade throughput for fidelity, so small differences in the load learned by its seeds translate into large differences in key rate.

For $T^*\ge5$\,s, the margin is large, throughput dominates the key rate, and the two rewards perform within 3\% of each other. At $T^*=0.5$\,s, as predicted, no controller generates a key. CACC-F, which also observes the fidelity, lowers its load as $T^*$ decreases; we analyze this adaptation on the 125\,km chain below. On the base chain, Vegas-NL comes closer to the best constant rate than any learned controller, consistent with its small delay target fitting the margin of these memories.

\paragraphB{125\,km chain}
We retrain all variants on randomized fiber chains with half-link delays of 50--150\,$\mu$s, bottleneck rates of 150--1000 pairs/s, 10--50 memories per port, $T^*\in[0.06,1]$\,s and 0--5\% BSM failures, and evaluate them for $T^*$ from 0.05 to 1\,s (Fig.~\ref{fig:real}). The best constant rate falls as $T^*$ shrinks, so the appropriate load depends on the memories. The chain uses the hardware parameters of Table~\ref{tab:params} with $t_u\approx0.012$\,s. At $T^*=0.05$\,s, signaling alone thus gives $B\approx0.24>0.216$, and no controller can generate a key.

Vegas keeps a few requests queued regardless of $T^*$ and therefore runs the chain almost fully loaded. On long-lived memories, this fixed delay target costs little fidelity, and Vegas is the best controller, exceeding the best constant rate by about 10\%. At $T^*=0.1$\,s, however, signaling leaves a margin of only $(0.216-0.12)\cdot0.1\,\mathrm{s}/2\approx5$\,ms of queueing delay, and each request queued ahead at the 396 pairs/s bottleneck adds about 2.5\,ms. The few requests that Vegas keeps queued thus exhaust the budget, and it generates no key. Reno and CUBIC, with longer queues, generate no key for $T^*\le0.2$\,s.

As predicted in Section~\ref{sec:problem}, CACC-C and CACC-K, which observe only transport feedback, keep essentially the same load at every $T^*$. CACC-F, in contrast, adapts its load to the memory quality. It cuts its load sharply at $T^*=0.05$\,s, keeps it moderate at 0.1\,s and raises it as $T^*$ grows. This is consistent with the reward~\eqref{eq:rskr}: below the threshold, delivering pairs earns nothing while losses are still penalized, and only CACC-F can detect this situation through its fidelity estimate.

At $T^*=0.1$\,s, CACC-F generates 36 bits/s, compared with 10 bits/s for CACC-K and none for CACC-C and Vegas. Without BSM failures, CACC-F is the only controller that keeps at least 71\% (up to 96\%) of the key rate of the best constant rate at every $T^*$ that allows a key. The ranking is similar with 2\% failures.

The secret-key reward thus makes learned control reliable when the margin is small, and the fidelity observation lets it adapt its load to memory quality, which transport feedback alone cannot do. Neither makes learning universally superior. A delay target that fits the memories is hard to beat, but, as the budget predicts, no fixed target fits all of them.

\subsection{Generalization and Competing Flows}\label{sec:q3}
\paragraphB{Chain length}
Having seen how CACC adapts to the memories, we finally ask whether its policies generalize. We evaluate policies trained with three repeaters on chains with one to seven repeaters ($\mu=2500$ pairs/s, $T^*=2$\,s, RTT fixed at 60\,ms). Each extra repeater adds a noisy BSM and further storage, so every key rate decreases with chain length. Without BSM failures, the key rate of CACC-K and CACC-F falls from about 1100 bits/s with one repeater to about 600 bits/s with seven, and their fidelity from about 0.94 to 0.90. Both stay within about 10\% of Vegas-NL, the best controller here, without retraining. Reno and CUBIC deliver roughly half of this key rate with one repeater and less on longer chains, because their queues lower the fidelity by about 0.05.

With a failure probability of 0.67\% per BSM, the end-to-end failure probability grows from 0.67\% with one repeater to $1-(1-0.0067)^7\approx4.6\%$ with seven. Reno, CUBIC and standard Vegas, which all reduce their windows on loss, then generate almost no key. The key rates of the learned controllers and Vegas-NL remain nearly unchanged.

\paragraphB{Competing flows}
A second form of generalization concerns competing users. Up to four independently controlled flows, all from $v_0$ to $v_n$, share the bottleneck of the base chain at $T^*=2$\,s (Fig.~\ref{fig:fairness}). With four flows, the single-flow-trained CACC-K and CACC-F sustain an aggregate key rate of about 920--940 bits/s, close to the 990 bits/s of Vegas and far above the 220 bits/s of CUBIC. They do not, however, share it fairly. Jain's index is 0.69 for CACC-K and 0.35 for CACC-F, compared with 0.99 for Vegas, and the least-served CACC-F flow obtains 16 bits/s, compared with 228 bits/s under Vegas.

Each agent maximizes its own key rate and has no incentive to yield capacity; in our runs, the earliest flow keeps most of it. Uncontrolled sending at rate $\mu$ yields little or no key once flows compete, because the combined load exceeds the capacity and builds long queues. Retraining with one to four flows, without a fairness term, does not resolve the imbalance: multi-flow-trained CACC-K reaches a Jain's index of only 0.42--0.52. Fair sharing therefore requires an explicit fairness objective or coordination between flows.

\section{Conclusion}
\label{sec:conclusion}

We presented Coherence-Aware Congestion Control (CACC),
a reinforcement learning-based approach for regulating
entanglement request rates in quantum repeater chains
using sequential swapping. Our evaluation shows that
CACC adapts to changing entanglement generation rates
and tolerates congestion-independent BSM failures
that substantially degrade loss-based controllers.
However, optimizing throughput alone can sacrifice
entanglement fidelity. A secret-key-oriented reward raises mean key generation by 41--54\% at short coherence times, and fidelity feedback lets the controller adapt its load to memory quality. The learned policies also
generalize across repeater-chain lengths without
retraining. Nevertheless, delay-based controllers remain
competitive or superior in some settings, and independently
controlled flows exhibit substantial unfairness.
These findings highlight the benefits of quantum-aware
rewards and feedback while motivating fairness-aware
learning objectives and fidelity-aware classical
congestion controllers.

\bibliographystyle{IEEEtran}
\bibliography{refs_navid}

@article{wehner2018quantum,
  author  = {Wehner, Stephanie and Elkouss, David and Hanson, Ronald},
  title   = {Quantum internet: A vision for the road ahead},
  journal = {Science},
  volume  = {362},
  number  = {6412},
  pages   = {eaam9288},
  year    = {2018}
}

@article{briegel1998quantum,
  author  = {Briegel, H.-J. and D{\"u}r, W. and Cirac, J. I. and Zoller, P.},
  title   = {Quantum repeaters: The role of imperfect local operations in quantum communication},
  journal = {Physical Review Letters},
  volume  = {81},
  number  = {26},
  pages   = {5932--5935},
  year    = {1998}
}

@article{werner1989quantum,
  author  = {Werner, Reinhard F.},
  title   = {Quantum states with {E}instein-{P}odolsky-{R}osen correlations admitting a hidden-variable model},
  journal = {Physical Review A},
  volume  = {40},
  number  = {8},
  pages   = {4277--4281},
  year    = {1989}
}

@article{bennett1992quantum,
  author  = {Bennett, Charles H. and Brassard, Gilles and Mermin, N. David},
  title   = {Quantum cryptography without {B}ell's theorem},
  journal = {Physical Review Letters},
  volume  = {68},
  number  = {5},
  pages   = {557--559},
  year    = {1992}
}

@article{shor2000simple,
  author  = {Shor, Peter W. and Preskill, John},
  title   = {Simple proof of security of the {BB84} quantum key distribution protocol},
  journal = {Physical Review Letters},
  volume  = {85},
  number  = {2},
  pages   = {441--444},
  year    = {2000}
}

@article{deandrade2025sequential,
  author  = {de Andrade, Matheus Guedes and Van Milligen, Emily A. and Bacciottini, Leonardo and Chandra, Aparimit and Pouryousef, Shahrooz and Panigrahy, Nitish K. and Vardoyan, Gayane and Towsley, Don},
  title   = {On the analysis of quantum repeater chains with sequential swaps},
  journal = {arXiv preprint arXiv:2405.18252},
  year    = {2024}
}

@article{brand2020efficient,
  author  = {Brand, Sebastiaan and Coopmans, Tim and Elkouss, David},
  title   = {Efficient computation of the waiting time and fidelity in quantum repeater chains},
  journal = {IEEE Journal on Selected Areas in Communications},
  volume  = {38},
  number  = {3},
  pages   = {619--639},
  year    = {2020}
}

@article{inesta2023optimal,
  author  = {I{\~n}esta, {\'A}lvaro G. and Vardoyan, Gayane and Scavuzzo, Lara and Wehner, Stephanie},
  title   = {Optimal entanglement distribution policies in homogeneous repeater chains with cutoffs},
  journal = {npj Quantum Information},
  volume  = {9},
  pages   = {46},
  year    = {2023}
}

@article{haldar2024fast,
  author  = {Haldar, Stav and Barge, Pratik J. and Khatri, Sumeet and Lee, Hwang},
  title   = {Fast and reliable entanglement distribution with quantum repeaters: Principles for improving protocols using reinforcement learning},
  journal = {Physical Review Applied},
  volume  = {21},
  pages   = {024041},
  year    = {2024}
}

@inproceedings{dahlberg2019link,
  author    = {Dahlberg, Axel and Skrzypczyk, Matthew and Coopmans, Tim and Wubben, Leon and Rozp{\k{e}}dek, Filip and Pompili, Matteo and Stolk, Arian and Pawe{\l}czak, Przemys{\l}aw and Knegjens, Robert and de Oliveira Filho, Julio and Hanson, Ronald and Wehner, Stephanie},
  title     = {A link layer protocol for quantum networks},
  booktitle = {Proceedings of ACM SIGCOMM},
  pages     = {159--173},
  year      = {2019}
}

@inproceedings{kozlowski2020designing,
  author    = {Kozlowski, Wojciech and Dahlberg, Axel and Wehner, Stephanie},
  title     = {Designing a quantum network protocol},
  booktitle = {Proceedings of ACM CoNEXT},
  pages     = {1--16},
  year      = {2020}
}

@article{bacciottini2025leveraging,
  author  = {Bacciottini, Leonardo and De Andrade, Matheus Guedes and Pouryousef, Shahrooz and Van Milligen, Emily A. and Chandra, Aparimit and Panigrahy, Nitish K. and Rao, Nageswara S. V. and Vardoyan, Gayane and Towsley, Don},
  title   = {Leveraging internet principles to build a quantum network},
  journal = {IEEE Network},
  volume    = {40},
  number    = {4},
  pages     = {24--32},
  year      = {2026},
  doi       = {10.1109/MNET.2025.3569494}
}

@article{xiao2024connectionless,
  author  = {Xiao, Zirui and Li, Jian and Xue, Kaiping and Li, Zhonghui and Yu, Nenghai and Sun, Qibin and Lu, Jun},
  title   = {A connectionless entanglement distribution protocol design in quantum networks},
  journal = {IEEE Network},
  volume  = {38},
  number  = {1},
  pages   = {131--139},
  year    = {2024}
}

@inproceedings{jacobson1988congestion,
  author    = {Jacobson, Van},
  title     = {Congestion avoidance and control},
  booktitle = {Proceedings of ACM SIGCOMM},
  pages     = {314--329},
  year      = {1988}
}

@misc{rfc9438,
  author       = {Xu, Lisong and Ha, Sangtae and Rhee, Injong and Goel, Vidhi and Eggert, Lars},
  title        = {{CUBIC} for Fast and Long-Distance Networks},
  howpublished = {RFC 9438},
  year         = {2023}
}

@misc{rfc6298,
  author       = {Paxson, Vern and Allman, Mark and Chu, Jerry and Sargent, Matt},
  title        = {Computing {TCP}'s Retransmission Timer},
  howpublished = {RFC 6298},
  year         = {2011}
}

@article{mathis1997macroscopic,
  author  = {Mathis, Matthew and Semke, Jeffrey and Mahdavi, Jamshid and Ott, Teunis},
  title   = {The macroscopic behavior of the {TCP} congestion avoidance algorithm},
  journal = {ACM SIGCOMM Computer Communication Review},
  volume  = {27},
  number  = {3},
  pages   = {67--82},
  year    = {1997}
}

@inproceedings{dong2015pcc,
  author    = {Dong, Mo and Li, Qingxi and Zarchy, Doron and Godfrey, P. Brighten and Schapira, Michael},
  title     = {{PCC}: Re-architecting congestion control for consistent high performance},
  booktitle = {Proceedings of USENIX NSDI},
  pages     = {395--408},
  year      = {2015}
}

@inproceedings{jay2019deep,
  author    = {Jay, Nathan and Rotman, Noga H. and Godfrey, P. Brighten and Schapira, Michael and Tamar, Aviv},
  title     = {A deep reinforcement learning perspective on {I}nternet congestion control},
  booktitle = {Proceedings of the 36th International Conference on Machine Learning (ICML)},
  series    = {PMLR},
  volume    = {97},
  year      = {2019}
}

@article{schulman2017proximal,
  author  = {Schulman, John and Wolski, Filip and Dhariwal, Prafulla and Radford, Alec and Klimov, Oleg},
  title   = {Proximal policy optimization algorithms},
  journal = {arXiv preprint arXiv:1707.06347},
  year    = {2017}
}

@article{brakmo1995vegas,
  author  = {Brakmo, Lawrence S. and Peterson, Larry L.},
  title   = {{TCP} {V}egas: End to end congestion avoidance on a global {I}nternet},
  journal = {IEEE Journal on Selected Areas in Communications},
  volume  = {13},
  number  = {8},
  pages   = {1465--1480},
  year    = {1995}
}

@article{lo2005efficient,
  author  = {Lo, Hoi-Kwong and Chau, H. F. and Ardehali, M.},
  title   = {Efficient quantum key distribution scheme and a proof of its unconditional security},
  journal = {Journal of Cryptology},
  volume  = {18},
  number  = {2},
  pages   = {133--165},
  year    = {2005}
}

@article{pouryousef2024asynchronous,
  author = {Pouryousef, Shahrooz and Shapourian, Hassan and Towsley, Don},
  title = {Analysis of Asynchronous Protocols for Entanglement Distribution in Quantum Networks},
  journal = {arXiv preprint arXiv:2405.02406},
  year = {2024},
  doi = {10.48550/arXiv.2405.02406}
}

\end{document}